\documentclass[11pt,a4paper]{article}
\usepackage[utf8]{inputenc}
\usepackage[T1]{fontenc}
\usepackage[margin=2.5cm]{geometry}
\usepackage{amsmath,amssymb,graphicx,xcolor,setspace}
\usepackage[super,sort&compress,comma]{natbib}
\usepackage[font=small]{caption}
\usepackage{hyperref}
\hypersetup{colorlinks=true,linkcolor=black,citecolor=blue,urlcolor=blue}

\usepackage[normalem]{ulem}

\newcommand{\EFexc}{\mathit{EF}_{\mathrm{exc}}}
\newcommand{\FP}{F_{\mathrm{P}}}
\title{\textbf{Tip-enhanced optically detected magnetic resonance (TODMR) overcomes the brightness--contrast trade-off}}
\author{\parbox{\linewidth}{\centering
Taeyoung Moon$^{1}$, Kijeong Park$^{1}$, Hyeongwoo Lee$^{1}$, Hyeonmin Oh$^{1}$,\\ Jeonguk Park$^{1}$, and Kyoung-Duck Park$^{1,2,3,*}$\\[8pt]
\small $^{1}$Department of Physics, Pohang University of Science and Technology (POSTECH), Pohang 37673, Republic of Korea\\
\small $^{2}$Department of Semiconductor Engineering, Pohang University of Science and Technology (POSTECH), Pohang 37673, Republic of Korea\\
\small $^{3}$Center for Multidimensional Carbon Materials (CMCM), Institute for Basic Science (IBS), Ulsan 44919, Republic of Korea\\[4pt]
\small $^{*}$e-mail: parklab@postech.ac.kr}}
\date{}
\begin{document}
\maketitle
\begin{abstract}\noindent
Increasing optical excitation makes diamond nitrogen-vacancy (NV) centers brighter but can simultaneously suppress the optically detected magnetic resonance (ODMR) contrast essential for sensitive quantum sensing. Here, we demonstrate that a plasmonic tip cavity can overcome this brightness--contrast trade-off through tip-enhanced ODMR (TODMR). By independently quantifying a $\sim$65-fold excitation enhancement and a 3.7-fold radiative decay rate enhancement, we disentangle the distinct roles of optical pumping and Purcell-enhanced emission in spin readout. Rate-equation analysis reveals that Purcell-accelerated optical cycling relieves pumping-induced contrast suppression, enabling fluorescence brightness and ODMR contrast to increase simultaneously. Compared with the same NV centers without the tip cavity, TODMR achieves a 2.2-fold enhancement in ODMR contrast and a $\sim$2-fold improvement in magnetic-field sensitivity. These findings establish Purcell engineering of spin-dependent optical dynamics as a promising strategy for enhancing the performance of solid-state quantum sensors.
\end{abstract}

A brighter quantum emitter is not necessarily a better quantum sensor. In diamond nitrogen-vacancy (NV) centers, stronger optical pumping increases the fluorescence photon rate but can simultaneously suppress the spin-dependent contrast that enables optically detected magnetic resonance (ODMR)\cite{degen2017rmp,schirhagl2014arpc,doherty2013physrep,rondin2014rpp}. Because magnetic-field sensitivity depends critically on both photon rate and ODMR contrast\cite{dreau2011prb,barry2020rmp}, increasing fluorescence brightness alone does not guarantee improved sensing performance. This brightness--contrast trade-off presents a fundamental challenge for NV-based quantum sensing, particularly in nanoscale scanning magnetometry\cite{maletinsky2012natnano,appel2016rsi,marchiori2022natrevphys}, where detecting weak magnetic signals requires high sensitivity and long acquisition times\cite{hedrich2020prapplied,barry2020rmp}. Because NV centers in scanning probes and nanodiamonds can be placed within nanometers of a target\cite{maze2008nature,balasubramanian2008nature,maletinsky2012natnano,kucsko2013nature}, NV-based sensing has revealed magnetic order in two-dimensional (2D) magnets and antiferromagnets\cite{thiel2019science,gross2017nature}, viscous electron flow in graphene\cite{ku2020nature} and the current activity of integrated circuits\cite{turner2020prapplied}, and it has detected nuclear magnetic resonance from nanoscale volumes down to single proteins\cite{mamin2013science,staudacher2013science,lovchinsky2016science} as well as magnetic signals from living cells\cite{lesage2013nature,casola2018natrevmater}.

The trade-off originates from the competition between microwave (MW)-driven spin transitions and spin-dependent optical cycling through the intersystem crossing (ISC)\cite{manson2006prb,robledo2011njp,tetienne2012njp,gupta2016josab}. Increasing the optical pumping rate can accelerate spin redistribution and suppress the MW-induced population mixing responsible for ODMR contrast\cite{dreau2011prb,jensen2013prb}. Plasmonic nanocavities modify this photophysics through two distinct mechanisms, the enhanced optical excitation and the Purcell-enhanced radiative decay. While stronger excitation increases photon emission, it can also further suppress spin contrast. In contrast, Purcell enhancement modifies the competition between radiative decay and spin-selective ISC, potentially preserving spin readout under stronger optical pumping. Whether these two cavity-induced effects cooperate or compete in determining the magnetic-field sensitivity remains an important unresolved question.

Previous studies have demonstrated substantial fluorescence enhancement and accelerated spontaneous emission from NV centers coupled to plasmonic nanostructures\cite{schietinger2009nanolett,kolesov2009natphys,choy2011natphoton,andersen2017nanolett,bogdanov2018nanolett}. However, enhanced photon emission does not necessarily imply improved spin readout, as the ODMR contrast depends on the underlying spin-dependent population dynamics. A shortened excited-state lifetime lowers the spin contrast under weak excitation\cite{wolf2015prb,bogdanov2017prb,hapuarachchi2024oe}, and rate-equation analyses predicted that the spin readout benefits from the Purcell effect only when the excitation rate is increased together\cite{wolf2015prb,bogdanov2017prb}. An increased ODMR contrast was reported for NV ensembles covered with metal nanoparticles\cite{guo2017ol} and for nanodiamonds in planar optical microcavities\cite{tibben2026advsci}, but the role of the Purcell effect in the spin readout was not identified. Experimentally resolving these competing effects remains challenging because plasmonic cavities simultaneously modify the excitation and radiative decay rates. In static structures, moreover, coupled and uncoupled emitters are different emitters. Establishing their individual roles therefore requires reversible cavity coupling to the same NV centers and independent determination of the two enhancement mechanisms.

Here, we introduce tip-enhanced optically detected magnetic resonance (TODMR) to disentangle the roles of excitation and Purcell enhancement in quantum spin readout, based on tip-enhanced cavity spectroscopy\cite{park2018natnano,lee2020nanophotonics,koo2026natcommun,lee2026nanolett,jung2026cap}. By reversibly coupling a plasmonic Au tip to the NV ensemble in a single nanodiamond, we directly compare ODMR with (on-cavity) and without (off-cavity) cavity coupling. Independent Raman and time-resolved photoluminescence (PL) measurements reveal a $\sim$65-fold local excitation enhancement and a 3.7-fold radiative decay rate enhancement. Using these independently determined parameters, a five-level rate-equation analysis reveals that excitation enhancement alone shifts the onset of pumping-induced contrast suppression to lower excitation powers, whereas Purcell-enhanced radiative decay helps maintain spin contrast under stronger optical pumping. Consequently, TODMR simultaneously enhances fluorescence brightness and ODMR contrast in the favorable pumping regime, achieving a 2.2-fold contrast enhancement and a $\sim$2-fold improvement in the best shot-noise-limited magnetic-field sensitivity at $\sim$8-fold lower excitation power. These findings establish the balance between excitation and Purcell enhancement as a design principle for cavity-enhanced quantum sensing with solid-state spin defects.

\subsection*{TODMR of NV centers}
We perform TODMR using a shear-force atomic force microscope (AFM) combined with a top-illumination optical setup (see Methods and Supplementary Fig.~1). Fig.~1a illustrates the experimental configuration. An electrochemically etched Au tip with an apex radius of $\sim$10~nm, tilted by 45$^\circ$ from the surface normal, is positioned above a single isolated nanodiamond (Supplementary Fig.~2) with a nominal size of $\sim$140~nm on a Si substrate. A 532~nm laser incident from the top and polarized in the tilt plane of the tip excites the NV centers. Because this polarization has a component along the tip axis, it drives the longitudinal plasmon response of the tip and confines the optical field at the apex\cite{park2018natnano,lee2020nanophotonics}. With an NV concentration of $\sim$1.5~ppm, the nanodiamond contains on the order of $10^2$ NV centers distributed over its volume (Methods). The MW field is delivered from an external antenna, and the PL is collected through the same objective lens. The tip--sample distance is regulated by shear-force feedback, so that the tip can be engaged to and retracted from the same nanodiamond without changing the focus, the MW field or the sample position. The same NV centers are therefore measured in the on-cavity and off-cavity configurations, and the difference between the two configurations is attributed to the tip cavity.

\begin{figure}[!htbp]\centering\includegraphics[width=\textwidth]{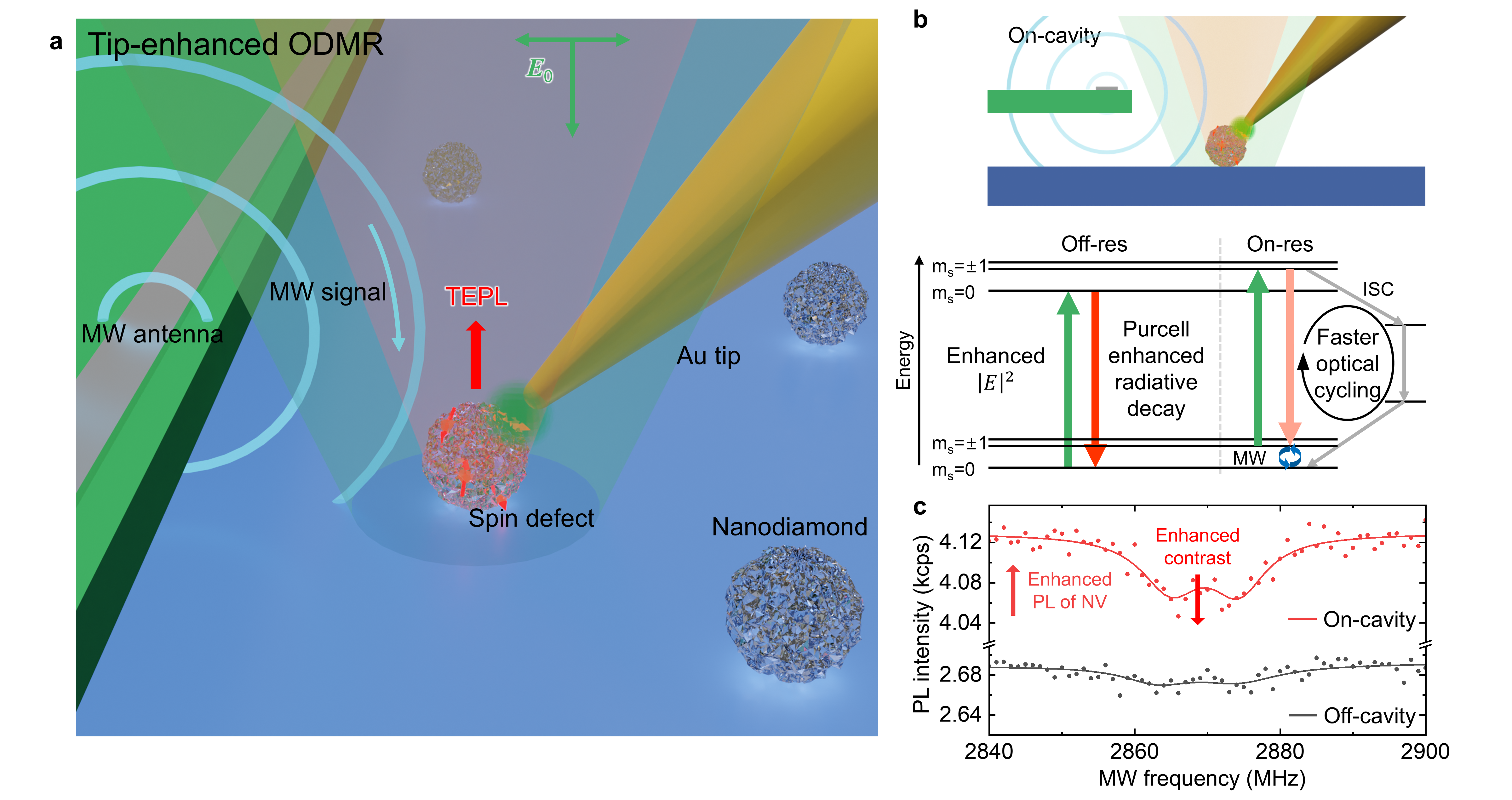}
\caption{\textbf{TODMR of NV centers.} \textbf{a} Schematic illustration of TODMR of NV centers in a nanodiamond with a Au tip, 532~nm excitation and an external MW antenna. \textbf{b} On-cavity configuration (top) and energy-level diagram of the NV center under off-resonant and on-resonant MW (bottom), with the enhanced excitation, the Purcell-enhanced radiative decay and the ISC. \textbf{c} ODMR spectra of the same nanodiamond in the on-cavity (red) and off-cavity (gray) configurations at an excitation power of 7.3~$\mu$W.}\end{figure}

Fig.~1b shows the energy-level diagram of the NV center. The spin-triplet ground state consists of the $m_{\mathrm{s}}=0$ and $m_{\mathrm{s}}=\pm1$ sublevels separated by $\sim$2.87~GHz. Optical excitation conserves the spin, and the excited state decays either radiatively, emitting a photon, or through the ISC to the metastable singlet state. The ISC rate of the $m_{\mathrm{s}}=\pm1$ sublevels is comparable to the radiative decay rate, whereas that of $m_{\mathrm{s}}=0$ is several times smaller\cite{robledo2011njp,tetienne2012njp,gupta2016josab}. An NV center in $m_{\mathrm{s}}=\pm1$ is therefore frequently shelved in the singlet state, whose lifetime is about an order of magnitude longer than that of the excited state, and emits fewer photons. In bulk diamond, the singlet state decays preferentially to $m_{\mathrm{s}}=0$, so that repeated optical cycles initialize the spin into $m_{\mathrm{s}}=0$. When a resonant MW field transfers population from $m_{\mathrm{s}}=0$ to $m_{\mathrm{s}}=\pm1$, the PL decreases, which constitutes the ODMR signal.

In the tip cavity, the enhanced local field increases the optical pumping rate and the Purcell effect increases the radiative decay rate, whereas the ISC rates are unchanged. The excited state is therefore depopulated radiatively more often before the ISC occurs, i.e., the optical cycle becomes faster. Fig.~1c shows representative ODMR spectra of the same nanodiamond measured at the same excitation power of 7.3~$\mu$W. In the on-cavity configuration, the photon count rate increases from $\sim$2.7 to $\sim$4.1~kcps and, at the same time, the resonance dips become about twice as deep. This simultaneous increase in brightness and contrast is not expected from stronger excitation alone, because a higher pumping rate prevents the MW field from mixing the spin populations and reduces the contrast, as discussed below. The tip cavity therefore acts on the spin readout beyond a simple increase of the pumping rate.

\subsection*{Independent quantification of excitation and Purcell enhancements}
To characterize the coupling between the NV centers and the tip cavity, we measure PL spectra while controlling the tip--sample distance $d$. As the tip approaches the nanodiamond from $d=50$ to 10~nm, the NV emission band at 600--800~nm increases steeply below $d\approx20$~nm (Fig.~2a). When the tip is approached and retracted stepwise to $d=$ 10, 7, 5, 7 and 10~nm, the tip-enhanced PL (TEPL) intensity follows reversibly (Fig.~2b), which excludes drift or tip-induced damage of the sample, and the spectral shape of the emission is maintained (Supplementary Fig.~3). Fig.~2c compares the distance dependence of the PL with that of the Raman signal of the Si substrate. Both increase steeply with decreasing $d$, which confirms the near-field origin of the PL enhancement. Such distance-dependent measurements thus provide a direct means to identify the near-field coupling of the NV centers to the tip cavity, i.e., the on-cavity configuration. At $d=10$~nm, however, the PL increases by $\sim$3.2 times, which is smaller than the increase of the Raman signal. The Raman signal arises from the Si surface directly below the apex, where the field is strongest, whereas the PL arises from NV centers distributed over the $\sim$140-nm nanodiamond, of which only those near the tip are strongly coupled.

\begin{figure}[!htbp]\centering\includegraphics[width=\textwidth]{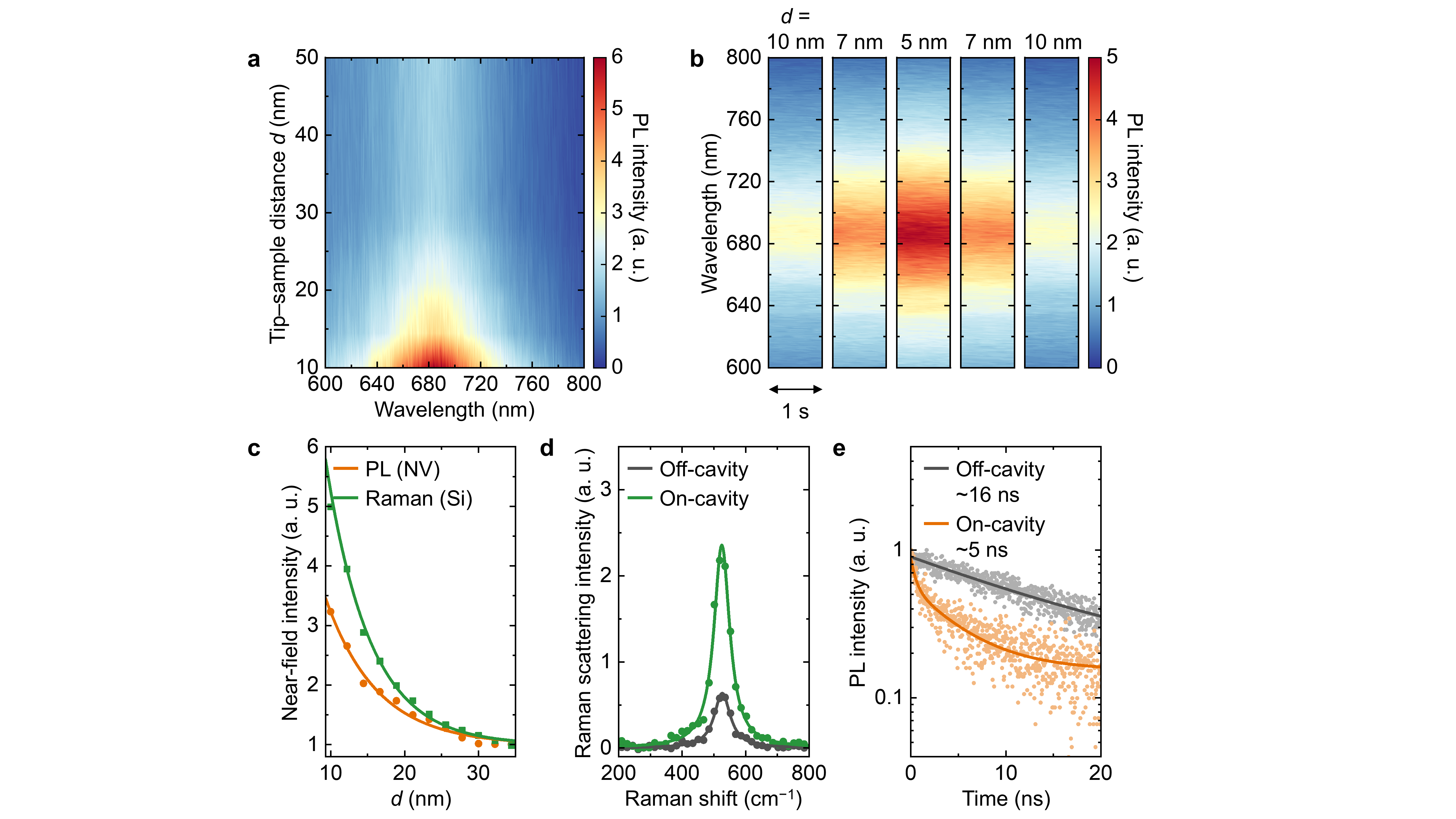}
\caption{\textbf{Excitation and radiative decay rate enhancements in the tip cavity.} \textbf{a} PL spectra as a function of the tip--sample distance $d$ during the tip approach. \textbf{b} PL spectra at stepwise distances of $d$ = 10, 7, 5, 7 and 10~nm. \textbf{c} Distance dependence of the NV PL intensity (orange) and the Si Raman intensity (green), normalized to the values at large $d$. The Raman data were measured in a separate tip approach. Lines: exponential fits. \textbf{d} Raman spectra of the Si substrate in the off-cavity (gray) and on-cavity (green) configurations. Lines: Lorentzian fits. \textbf{e} Time-resolved PL decay in the off-cavity (gray, $\sim$16~ns) and on-cavity (orange, $\sim$5~ns) configurations. Lines: fits.}\end{figure}

The PL enhancement contains two contributions, the increased excitation rate due to the localized optical field at the tip apex and the increased radiative decay rate due to the Purcell effect\cite{park2018natnano,lee2020nanophotonics,koo2026natcommun,lee2026nanolett}. Because both excitation enhancement and Purcell enhancement increase the PL intensity, their individual contributions cannot be distinguished from PL measurements alone. We therefore determine the two enhancement factors independently using Raman scattering and time-resolved PL measurements, respectively. The excitation enhancement is obtained from the Raman scattering of Si, which involves no excited-state population and therefore reflects only the local field. Because the Raman shift of the 520~cm$^{-1}$ peak is small, the incident and scattered fields are enhanced by nearly the same factor, and the Raman intensity scales with the fourth power of the local field. The first-order Raman peak increases by $\sim$3.8 times in the on-cavity configuration (Fig.~2d). This ratio underestimates the local enhancement, because the enhanced signal originates only from the area below the tip apex, whereas the off-cavity signal is collected from the whole focal spot. We therefore multiply the intensity ratio by the ratio of the far-field focal area to the near-field area, $(r_{\mathrm{FF}}/r_{\mathrm{tip}})^2=1.1\times10^{3}$, where $r_{\mathrm{FF}}=\lambda/(2\mathrm{NA})=332.5$~nm is the radius of the focal spot ($\lambda=532$~nm, NA $=0.8$) and $r_{\mathrm{tip}}=10$~nm is the apex radius of the tip\cite{kang2022natcommun}. This gives a Raman enhancement factor of $\sim$4.2$\times$10$^{3}$ (Supplementary Note~1). Because the excitation rate scales with the local intensity, i.e., the second power of the field amplitude, the enhancement factor of the excitation intensity is $\EFexc =|E_{\mathrm{loc}}/E_0|^2\sim$65, where $E_0$ is the incident field. This corresponds to a field-amplitude enhancement of $\sim$8. Finite-difference time-domain (FDTD) simulations of a Au tip above the Si surface give $\EFexc$ of $\sim$93 (Supplementary Fig.~4), which confirms that the measured value is readily attainable. Note that $\EFexc$ is evaluated on the surface directly below the tip apex, and we use it as the excitation enhancement for the NV centers coupled to the tip cavity.

The radiative decay rate enhancement, in turn, appears in the excited-state lifetime, which does not depend on the excitation rate. The PL lifetime decreases from $\sim$16~ns in the off-cavity configuration to $\sim$5~ns in the on-cavity configuration (Fig.~2e). The off-cavity lifetime lies within the range of 15--24~ns reported for NV ensembles in nanodiamonds on a dielectric substrate\cite{bogdanov2017prb}, and the shortened on-cavity lifetime reflects the increased local density of optical states at the tip apex. From this lifetime shortening, we obtain a Purcell factor of $\FP=3.7$, taking into account that the ISC is a non-radiative channel not modified by the cavity\cite{mohtashami2013njp,radko2016oe} (Supplementary Note~2). The tip cavity thus increases the pumping rate by $\sim$65 times and the radiative decay rate by 3.7 times. Because the NV centers are distributed over the nanodiamond, $\EFexc$ and $\FP$ represent effective values for the NV centers that contribute to the on-cavity signal. Because both values are determined independently of the ODMR measurement, they enter the rate-equation analysis below without adjustment. With these two factors fixed, the role of each enhancement in the spin readout can be examined without fitting them to the ODMR data.

\subsection*{Distinct roles of excitation and Purcell enhancements in spin contrast}
To understand how the tip cavity improves ODMR contrast, we use a five-level rate-equation model that describes the optical and spin dynamics of NV centers (Fig.~3 and Supplementary Note~3). The model includes the optical pumping rate $R_{\mathrm{p}}$, the radiative decay rate $k_{\mathrm{r}}$, the spin-dependent ISC rates $k_{\mathrm{ISC},0}$ and $k_{\mathrm{ISC},\pm1}$, the singlet-state relaxation and the MW transition rate $k_{\mathrm{mw}}$. The ISC and singlet rates are taken from the literature\cite{robledo2011njp,tetienne2012njp,gupta2016josab}, and the remaining parameters, including the fraction $\beta$ of the singlet decay to $m_{\mathrm{s}}=\pm1$, are determined by fitting the model to the ODMR measurements in Fig.~4 (Supplementary Note~3). The tip cavity modifies only the pumping and radiative decay rates through $R_{\mathrm{p}}\rightarrow \EFexc R_{\mathrm{p}}$ and $k_{\mathrm{r}}\rightarrow \FP k_{\mathrm{r}}$, respectively. Because $\EFexc$ and $\FP$ are independently determined from the optical measurements, their individual effects on ODMR contrast can be examined without treating them as fitting parameters.

\begin{figure}[!htbp]\centering\includegraphics[width=\textwidth]{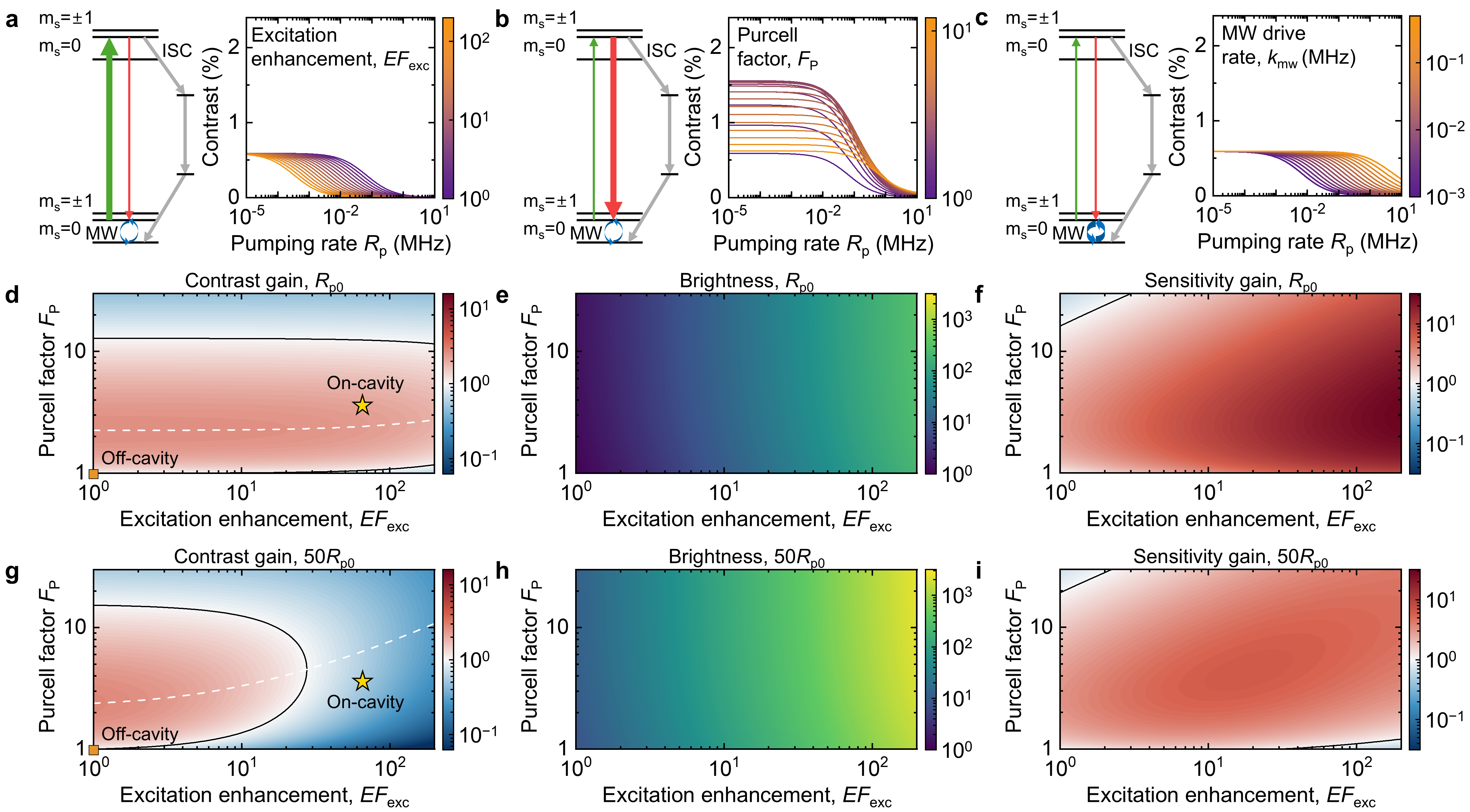}
\caption{\textbf{Rate-equation analysis of the spin contrast in the tip cavity.} \textbf{a--c} Calculated ODMR contrast as a function of the pumping rate $R_{\mathrm{p}}$ for different excitation enhancements $\EFexc$ at $\FP=1$ (\textbf{a}), Purcell factors $\FP$ at $\EFexc =1$ (\textbf{b}) and MW transition rates $k_{\mathrm{mw}}$ at $\EFexc =\FP=1$ (\textbf{c}). Insets: energy-level diagrams indicating the varied rate. \textbf{d--i} Contrast gain (\textbf{d}, \textbf{g}), brightness (\textbf{e}, \textbf{h}) and sensitivity gain (\textbf{f}, \textbf{i}) as functions of $\EFexc$ and $\FP$ at the pumping rates $R_{\mathrm{p0}}=2.5\times10^{-4}$~MHz (\textbf{d--f}) and $50R_{\mathrm{p0}}$ (\textbf{g--i}). The contrast gain and the sensitivity gain are relative to the off-cavity condition at the same pumping rate, and the brightness is relative to the off-cavity condition at $R_{\mathrm{p0}}$. Black lines: gain of 1. White dashed lines: optimal $\FP$ for each $\EFexc$. Stars: measured on-cavity condition ($\EFexc =64.8$, $\FP=3.7$). Squares: off-cavity condition ($\EFexc =\FP=1$).}\end{figure}

In continuous-wave ODMR, the resonant MW field transfers NV centers from the bright $m_{\mathrm{s}}=0$ state to the darker $m_{\mathrm{s}}=\pm1$ states. The contrast is therefore proportional to the product of the transferred population, $\Delta n$, and the difference in the ISC probability per optical excitation between $m_{\mathrm{s}}=\pm1$ and $m_{\mathrm{s}}=0$, $\Delta p$ (Supplementary Fig.~5). Increasing the excitation rate alone enhances fluorescence but also accelerates ISC-mediated spin redistribution relative to MW-driven spin mixing. When the spin-changing optical cycles become faster than the MW transition (strong pumping), the MW field can no longer mix the $m_{\mathrm{s}}=0$ and $m_{\mathrm{s}}=\pm1$ populations, and $\Delta n$ and the contrast decrease. Excitation enhancement therefore leaves the weak-pumping contrast of 0.59\% unchanged but shifts the onset of its suppression to an $\EFexc$-fold lower pumping rate (Fig.~3a), indicating that stronger optical excitation alone cannot overcome the brightness--contrast trade-off.

Purcell enhancement has a different effect on spin readout (Fig.~3b). Because it accelerates only the radiative decay, it lowers the ISC probability per optical excitation for both spin states, by 3.1 times for $m_{\mathrm{s}}=0$ and by 2.4 times for $m_{\mathrm{s}}=\pm1$ at $\FP=3.7$ (Supplementary Fig.~5). This has two opposing consequences. NV centers transferred to $m_{\mathrm{s}}=\pm1$ are darkened less, so that $\Delta p$ decreases. At the same time, NV centers in $m_{\mathrm{s}}=0$ pass less often through the singlet state, which in our nanodiamond decays to $m_{\mathrm{s}}=\pm1$ with a fraction $\beta=0.69$ and thus scrambles the spin. This value is larger than those reported for NV centers in bulk diamond and reflects the degraded spin properties of NV ensembles in nanodiamonds caused by lattice strain, surface effects and charge-state conversion\cite{rathi2026acsnano,reineck2019ppsc,olivares2022nrl}. Suppressing this leak keeps more NV centers in $m_{\mathrm{s}}=0$ off resonance, so that the MW field transfers more of them and $\Delta n$ increases. This increase in $\Delta n$ outweighs the decrease in $\Delta p$, raising the calculated ODMR contrast from 0.59\% to 1.37\% at weak pumping when only the Purcell enhancement is considered. At larger $\FP$, $\Delta n$ increases more slowly while $\Delta p$ keeps decreasing, so that the weak-pumping contrast is maximal at $\FP\sim$2.2 (1.55\%, Supplementary Fig.~5). In contrast, for NV centers with efficient spin polarization, the decrease in $\Delta p$ can dominate and reduce the contrast, consistent with previous studies\cite{wolf2015prb,bogdanov2017prb} (Supplementary Fig.~6).

At stronger pumping, Purcell enhancement provides an additional benefit by reducing the probability of spin-changing ISC during each optical cycle. This allows MW-driven spin mixing to remain effective at higher pumping rates, delaying the suppression of ODMR contrast (Fig.~3b). Increasing the MW transition rate similarly delays contrast suppression (Fig.~3c), confirming the competition between optical spin redistribution and MW-driven transitions. Unlike the contrast improvement at weak pumping, which depends on the singlet decay branching, this effect is predicted to occur across different spin-polarization conditions (Supplementary Fig.~6). The excitation enhancement thus sets the pumping rate at which $\Delta n$ begins to decrease, whereas the Purcell effect increases $\Delta n$ and delays its decrease to stronger pumping.

We next evaluate how these competing mechanisms affect the shot-noise-limited magnetic-field sensitivity\cite{dreau2011prb,barry2020rmp},
\begin{equation}
\eta=\frac{4}{3\sqrt{3}}\,\frac{h}{g\mu_{\mathrm{B}}}\,\frac{\Delta\nu}{C\sqrt{R}},
\end{equation}
where $h$ is the Planck constant, $g$ is the electron $g$-factor, $\mu_{\mathrm{B}}$ is the Bohr magneton, $\Delta\nu$ is the mean linewidth of the two resonances, $C$ is the contrast and $R$ is the detected photon count rate.

The calculated contrast, brightness and sensitivity gains are summarized in Fig.~3d--i at two pumping rates, $R_{\mathrm{p0}}$ and $50R_{\mathrm{p0}}$. At $R_{\mathrm{p0}}$, the spin-changing optical cycles of the on-cavity NV centers remain slower than the MW transition (weak pumping), whereas at $50R_{\mathrm{p0}}$ they are faster (strong pumping). At weak pumping, excitation enhancement increases brightness while Purcell enhancement can improve or maintain ODMR contrast, leading to better sensitivity (Fig.~3d--f). At stronger pumping, excessive excitation enhancement suppresses contrast, and a larger Purcell factor is required to maintain the sensing advantage (Fig.~3g--i). The optimal Purcell factor (white dashed lines) stays at $\FP\sim$2.3--2.7 at $R_{\mathrm{p0}}$, whereas at $50R_{\mathrm{p0}}$ it increases from $\sim$2.4 to $\sim$11 as $\EFexc$ increases from 1 to 200. For the measured cavity parameters ($\EFexc =64.8$ and $\FP=3.7$), the model predicts a contrast gain of 2.1 at weak pumping but only 0.56 at strong pumping. These results show that optimal sensing requires balancing excitation enhancement with Purcell-enhanced radiative decay, rather than maximizing either effect independently. Importantly, the Purcell effect provides the mechanism for overcoming the brightness--contrast trade-off within an appropriate pumping regime.

\subsection*{Enhanced ODMR contrast and sensitivity}
We next compare the rate-equation analysis with the ODMR spectra of the same nanodiamond measured in the on-cavity and off-cavity configurations at different excitation powers from 7.3 to 87~$\mu$W at the sample plane (Fig.~4a--c and Supplementary Fig.~7). Without a bias magnetic field, the two $m_{\mathrm{s}}=\pm1$ resonances appear as two dips at $\sim$2865 and $\sim$2874~MHz, split by local strain. At 7.3~$\mu$W, the on-cavity dips are 2.2 times deeper than the off-cavity dips (1.32\% and 0.61\%). This advantage vanishes as the power increases. The two contrasts become comparable at 53~$\mu$W, and at 87~$\mu$W the on-cavity contrast falls below the off-cavity contrast (0.19\% and 0.54\%).

\begin{figure}[!htbp]\centering\includegraphics[width=\textwidth]{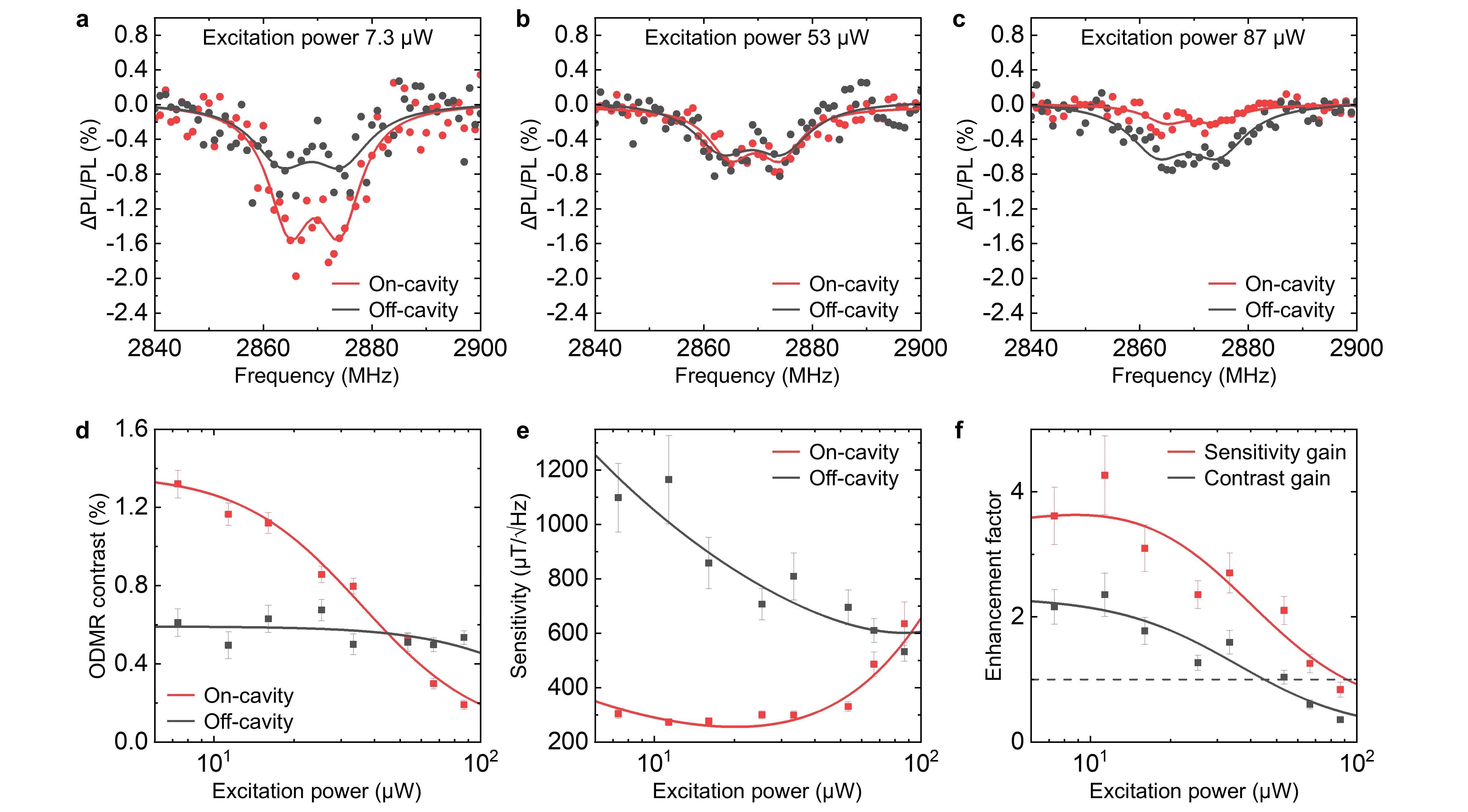}
\caption{\textbf{Enhanced ODMR contrast and sensitivity in the tip cavity.} \textbf{a--c} ODMR spectra in the on-cavity (red) and off-cavity (gray) configurations at excitation powers of 7.3 (\textbf{a}), 53 (\textbf{b}) and 87~$\mu$W (\textbf{c}). \textbf{d} ODMR contrast and \textbf{e} magnetic-field sensitivity as functions of excitation power. Points: measured values. Lines: rate-equation model (\textbf{d}) and sensitivity calculated from the model contrast (\textbf{e}). \textbf{f} Enhancement factors of the contrast, $C_{\mathrm{On}}/C_{\mathrm{Off}}$, and the sensitivity, $\eta_{\mathrm{Off}}/\eta_{\mathrm{On}}$, at the same excitation power. Error bars: standard errors of the fits. Excitation powers are given at the sample plane.}\end{figure}

The rate-equation model reproduces this power dependence (Fig.~4d). At low power, the optical cycles that pass through the ISC and change the spin are much slower than the mixing of the spin populations by the MW field even for the on-cavity NV centers ($\sim$5\% of the MW mixing rate at 7.3~$\mu$W), so that the MW field mixes the $m_{\mathrm{s}}=0$ and $m_{\mathrm{s}}=\pm1$ populations to 50:50 on resonance. The Purcell effect then increases $\Delta n$, and the calculated on-cavity contrast is 1.31\% compared with 0.59\% for the off-cavity NV centers, which explains the 2.2-fold enhancement. With the excitation enhancement alone, the model gives only 0.52\% (Supplementary Fig.~8). Because the on-cavity NV centers are pumped $\sim$65 times more strongly, however, these optical cycles catch up with the MW mixing at $\sim$36~$\mu$W. Above this power, the MW field can no longer mix the populations to 50:50, and $\Delta n$ and the on-cavity contrast decrease while the off-cavity contrast stays at its weak-pumping value, so that the two contrasts cross at $\sim$45~$\mu$W. At 87~$\mu$W, they are $\sim$5.5 times faster than the MW mixing, and the $m_{\mathrm{s}}=0$ fraction of the ground-state population remains at 57\% on resonance (58\% off resonance), leaving only a small $\Delta n$. For the off-cavity NV centers, the optical cycles would catch up with the MW mixing only at $\sim$190~$\mu$W. Without the Purcell effect, the on-cavity NV centers would reach this point already at $\sim$21~$\mu$W, because the Purcell effect lowers the ISC probability per optical cycle, which slows the spin-changing optical cycles and thus extends the enhanced contrast to higher power.

The sensitivity follows from this behavior (Fig.~4e). In the off-cavity configuration, the contrast stays constant, so that the sensitivity calculated with Eq.~(1) improves with power only through the increasing count rate and reaches 532~$\mu$T~Hz$^{-1/2}$ at 87~$\mu$W, the highest power measured. In the on-cavity configuration, the high contrast at low power coincides with the brightness provided by the tip cavity, and the sensitivity reaches its best value of 273~$\mu$T~Hz$^{-1/2}$ already at 11~$\mu$W. Within the measured power range, the tip cavity thus provides a $\sim$2-fold better sensitivity at $\sim$8-fold lower excitation power. Compared at the same power, the sensitivity enhancement reaches 4.3 at 11~$\mu$W and originates mainly from the contrast enhancement (Fig.~4f). The count rate increases only by 1.5--3.0 times, because $\EFexc$ is evaluated at the field maximum below the tip apex, whereas the NV centers are distributed over the $\sim$140-nm nanodiamond and only those near the surface are strongly coupled. At high power, the suppression of the on-cavity contrast outweighs the increase in the count rate, and the enhancement decreases to $\sim$1.

The tip cavity thus provides the Purcell-enhanced contrast and the cavity-enhanced brightness together, and the resulting $\sim$2-fold better sensitivity shortens the measurement time required for a given signal-to-noise ratio by $\sim$4 times. A tip carrying a nanodiamond could therefore be used for the inspection of nanoscale magnetic textures and current distributions, such as those in 2D magnets and integrated circuits\cite{thiel2019science,turner2020prapplied}.

\section*{Conclusions}
We have demonstrated that a plasmonic tip cavity improves the ODMR contrast and the sensitivity of NV centers through the Purcell effect. Whereas the excitation enhancement alone shifts the pumping-induced suppression of the contrast to lower excitation power, the Purcell effect ($\FP=3.7$) makes the optical cycle faster and lowers the ISC probability, which increases the population transferred by the MW field and lets the MW field mix the spin populations under stronger pumping, so that the contrast and the brightness increase simultaneously, overcoming the brightness--contrast trade-off of conventional ODMR. TODMR separates these roles by comparing the same emitters in the on-cavity and off-cavity configurations, and the rate-equation analysis provides a design rule, in which the Purcell factor is matched to the pumping rate set by the excitation enhancement through the tip--sample distance and the tip plasmon resonance. These results open a route to cavity-enhanced scanning quantum sensing. Scanning NV magnetometry has so far relied on diamond cantilevers and pillars\cite{maletinsky2012natnano} or nanodiamonds attached to AFM tips\cite{rondin2012apl}, in which the photon collection is improved by shaping the diamond\cite{hedrich2020prapplied} but the photophysics of the NV center is unchanged. A plasmonic Au tip carrying a nanodiamond would combine the nanoscale positioning of these probes with the Purcell-enhanced spin readout, and the improved sensitivity would shorten the acquisition time of magnetic images of 2D magnets, antiferromagnetic textures and current flow in nanoscale devices\cite{thiel2019science,gross2017nature,ku2020nature}.

\section*{Methods}
\subsection*{Sample preparation}
Carboxylated red fluorescent nanodiamonds with a nominal size of 140~nm and an NV concentration of $\sim$1.5~ppm (Ad\'amas Nanotechnologies) were spin-coated on a Si substrate. A single isolated nanodiamond was identified by AFM topography, and all optical and ODMR measurements were performed on this nanodiamond.

\subsection*{Tip-enhanced cavity spectroscopy}
The Au tip (apex radius of $\sim$10~nm) was prepared by the refined electrochemical etching protocol\cite{neacsu2005apb} and attached to a quartz tuning fork with a resonance frequency of $\sim$32.768~kHz. The tip--sample distance was regulated by the shear-force feedback using a digital AFM controller (R9+, RHK Technology). The sample was mounted on a piezoelectric transducer (P-611.3X, Physik Instrumente) for XY scanning and atomic-force feedback with a positioning precision of $<$0.1~nm, and the tip position was controlled by piezo actuators (9062-XYZ-PPP-M, Newport). The tip was tilted by 45$^\circ$ with respect to the surface normal. A continuous-wave 532~nm laser passed through a half-wave plate to align its polarization in the tilt plane of the tip. The beam was focused onto the tip apex from the top with an objective lens (LMPLFLN100X, NA = 0.8, Olympus). The emitted light was collected with the same objective lens in the backscattering geometry, filtered with a long-pass filter, and sent either to a spectrometer (Kymera 328i, $f$ = 328~mm, Andor) with a thermoelectrically cooled charge-coupled device (iDus 420, Andor) or to silicon avalanche photodiodes (SPCM-AQRH-14-FC, Excelitas Technologies). The on-cavity and off-cavity configurations correspond to the engaged tip ($d\sim$10~nm) and the retracted tip, respectively. All excitation powers are given at the sample plane.

The PL and Raman spectra were recorded during the tip approach and at stepwise set points of the shear-force feedback with exposure times of 0.1--0.5~s per spectrum. The PL intensity was integrated over 620--800~nm, and the intensity of the Si Raman peak at 520~cm$^{-1}$ was evaluated. For the time-resolved PL measurements, a 470~nm pulsed laser (LDH-P-C-470, PicoQuant) with a pulse width below 80~ps and a repetition rate of 2.5~MHz excited the NV centers. The PL was detected with the avalanche photodiode, and time-correlated single-photon counting (quTAG-MC, qutools) determined the delay between the laser synchronization signal and the detected photons. The off-cavity decay was fitted with a single-exponential function and the on-cavity decay with a bi-exponential function.

\subsection*{ODMR measurement}
The MW signal from an RF signal generator (SynthNV PRO, Windfreak Technologies) was amplified with an RF amplifier (ZHL-16W-43-S, Mini-Circuits) and delivered through an RF circulator to an antenna placed several hundred micrometers from the sample. The same MW output was used for all measurements. The MW frequency was swept from 2840 to 2900~MHz in steps of 1~MHz with a dwell time of 20~ms, and 50 sweeps were averaged. The photon counts from the avalanche photodiode were acquired for each frequency step with a data acquisition device (USB-6341, National Instruments) triggered by the signal generator. No bias magnetic field was applied. The spectra were normalized to the off-resonant count rate and fitted with two Lorentzian functions, whose resonance frequencies and linewidths were shared over all excitation powers for each configuration because the power dependence of the linewidths was negligible.

\subsection*{FDTD simulation}
The optical field was calculated with a commercial FDTD solver (FDTD Solutions, Lumerical). A Au tip with an apex radius of 10~nm, a full cone angle of 35$^\circ$ and a length of 150~nm, tilted by 45$^\circ$, was placed 10~nm above a Si substrate. A plane wave polarized in the tilt plane of the tip was incident from the top. The dielectric functions of Au and Si were taken from Johnson and Christy\cite{johnson1972prb} and Palik\cite{palik1998handbook}, respectively. A mesh size of 0.5~nm was used around the gap. The field was normalized to that of a simulation without the tip, and the excitation enhancement was evaluated on the Si surface below the tip apex.

\section*{Data availability}
The data that support the findings of this study are available within the paper and its Supplementary Information.

\bibliographystyle{naturemag}
\bibliography{refs}

\section*{Acknowledgements}
We thank Ben Whitefield and Igor Aharonovich (University of Technology Sydney) for helpful discussions on the ODMR setup.

\section*{Funding}
This work was supported by grants (RS-2025-02217103, RS-2025-00559639, RS-2025-17492968, ITRC RS-2022-00164799).

\section*{Author contributions}
T.M. and K.-D.P. conceived the experiments. T.M., K.P. and J.P. built the ODMR setup. T.M. and H.O. performed the optical measurements, and T.M. performed the ODMR measurements and the FDTD simulations. T.M. and H.L. performed the rate-equation analysis. T.M. and K.-D.P. analyzed the data, and all authors discussed the results. T.M. and K.-D.P. wrote the manuscript with contributions from all authors. K.-D.P. supervised the project.

\section*{Competing interests}
The authors declare no competing interests.

\section*{Additional information}
\textbf{Supplementary information} is available for this paper.\\
\textbf{Correspondence} and requests for materials should be addressed to Kyoung-Duck Park.

\end{document}